\documentclass[conference]{IEEEtran}
\IEEEoverridecommandlockouts
\usepackage{algorithm,algorithmic}
\usepackage{cite}
\usepackage{amsmath,amssymb,amsfonts}
\usepackage{algorithmic}
\usepackage{graphicx}
\usepackage{textcomp}
\usepackage{xcolor}
\def\BibTeX{{\rm B\kern-.05em{\sc i\kern-.025em b}\kern-.08em
    T\kern-.1667em\lower.7ex\hbox{E}\kern-.125emX}}

\usepackage{tikz,pgf}
\usepackage{epstopdf}
\usepackage{amsmath,amssymb,amsfonts,bm}
\usepackage{subfigure}
\usepackage{psfrag}
\usepackage[dvips]{epsfig}
\usepackage{amsthm}
\usepackage{color}
\usepackage[usenames,dvipsnames]{pstricks}
\usepackage{epsfig}
\usepackage{pst-grad} 
\usepackage{pst-plot} 
\usepackage{enumerate}
\usepackage{amsbsy}
\usepackage{amssymb}
\usepackage{amsthm}
\usepackage{amscd}
\usepackage{subfigure}
\usepackage{color}
\usepackage{cite}
\usepackage{notoccite}
\usepackage{stackrel}

\begin{document}

\title{Complementary-Set Peak-Sidelobe Waveform Design for Multiuser {MIMO-ISAC}
}

\author{\IEEEauthorblockN{Matin Motavali-Bashi }
\IEEEauthorblockA{\textit{ECE Department} \\
\textit{Isfahan University of Technology}\\
Isfahan, Iran \\
m.motavali@ec.iut.ac.ir}
\and
\IEEEauthorblockN{Omid Rezaei}
\IEEEauthorblockA{\textit{EE Department} \\
\textit{Sharif University of Technology}\\
Tehran, Iran \\
omid.rezaeihajiabadi@ee.sharif.edu}
\and
\IEEEauthorblockN{Mohammad Mahdi Naghsh}
\IEEEauthorblockA{\textit{ECE Department} \\
\textit{Isfahan University of Technology}\\
Isfahan, Iran \\
mm\_naghsh@cc.iut.ac.ir}
\and
\hspace{210pt}\IEEEauthorblockN{Seyed Mohammad Karbasi}
\IEEEauthorblockA{\hspace{210pt}\textit{EE Department} \\
\hspace{210pt}\textit{Sharif University of Technology}\\\hspace{210pt}
Tehran, Iran \\
\hspace{210pt}m.karbasi@sharif.edu}
}

\maketitle

\begin{abstract}
This paper investigates peak sidelobe level (PSL) minimization for multiuser multiple-input multiple-output (MIMO) integrated sensing and communication (ISAC) systems using complementary sets of sequences (CSS). A set of constant-modulus MIMO waveforms is jointly designed for radar sensing and downlink data transmission. Specifically, the radar criterion combines the aperiodic correlation functions across consecutive pulses to exploit complementary sidelobe cancellation while accounting for both auto- and cross-correlations among the transmitted waveforms. Meanwhile, symbol-level constructive interference (CI) is incorporated to satisfy the communication requirements of multiple users. These requirements are jointly captured in a nonconvex waveform-design problem, which is addressed using an $\ell_p$-norm approximation of the complementary PSL, a squared-hinge penalty for CI constraint violations, and a majorization-minimization (MM) algorithm with closed-form updates of the unimodular waveform elements. Numerical results demonstrate substantial PSL reduction
through complementary sidelobe cancellation and
characterize the trade-off between radar sidelobe
suppression and communication reliability.
\end{abstract}
\section{Introduction}\label{sec:introduction}
The increasing demand for wireless spectrum has stimulated growing interest in the integration of radar sensing and wireless communications. Integrated sensing and communication (ISAC) allows the two functions to share spectrum and hardware resources and, in fully integrated systems, to operate using the same transmitted signal \cite{ZhangOverview2021,LiuSurvey2022}. However, radar sensing and data transmission impose different requirements on the waveform. Joint waveform design is therefore essential to achieving a suitable balance between sensing and communication performance \cite{11283104}.

In multiple-input multiple-output (MIMO) ISAC systems, multiple transmit antennas provide additional degrees of freedom for serving communication users while performing radar sensing. Symbol-level precoding can further exploit constructive interference (CI) to meet the users' communication requirements \cite{RangLiu2021}. Much of the early work on dual-functional waveform design focused on transmit beampattern shaping. Although beampattern control is important for directing the transmitted energy, it does not necessarily guarantee low range sidelobes. In pulse-compression radar, high sidelobes may mask weak targets in the presence of strong ones, motivating waveform designs that explicitly account for correlation properties.

Accordingly, several ISAC waveform design methods have considered range-sidelobe suppression. Feng \emph{et al.}~\cite{Feng2025} proposed a MIMO orthogonal frequency-division multiplexing (OFDM) waveform design with a weighted peak/integrated sidelobe measure and CI-based communication requirements. In~\cite{Ji2025}, peak sidelobe level (PSL) reduction was addressed in an OFDM dual-functional system while considering symbol error rate and constant-envelope transmission. Zhang \emph{et al.}~\cite{ZhangMIMO2025} studied MIMO-ISAC waveform and receive-filter design with explicit control of the maximum range sidelobe level. These approaches account for range sidelobes in joint radar and communication design, but they do not consider sidelobe reduction through the combined correlation functions of multiple complementary MIMO pulses.

Complementary sets of sequences (CSS) offer an effective approach to range-sidelobe suppression by exploiting the cancellation of aperiodic correlation sidelobes when the correlation functions of the sequences within a set are summed. This property has also been explored in joint radar and communication waveform design. In~\cite{Li2023}, a single-transmit-antenna system was considered, in which separate groups of waveforms were assigned to communication and radar sidelobe reduction. Zhang \emph{et al.}~\cite{ZhangCSS2024} studied CSS-based waveform and receive-filter design for a single-transmit-antenna ISAC system using a complementary integrated sidelobe level (CISL) criterion and a communication-interference measure. However, these works do not address CSS-based PSL minimization, which explicitly controls the peak of the combined correlation sidelobes, particularly in a multiuser MIMO setting where all pulses also carry communication data.

In this paper, we introduce a CSS-based PSL minimization framework for multiuser MIMO-ISAC. The proposed design exploits complementary sidelobe cancellation by coherently combining the aperiodic correlation functions across successive pulses for each transmit-antenna pair. Unlike integrated sidelobe criteria, the proposed PSL criterion directly minimizes the maximum magnitude of the resulting auto- and cross-correlations. Meanwhile, all pulses carry the intended communication symbols, and symbol-level constructive interference (CI) is incorporated to accommodate the multiuser communication requirements. This formulation brings complementary-set-based PSL minimization and multiuser MIMO communications into a unified constant-modulus waveform design. Extensive numerical results demonstrate significant PSL reduction through complementary sidelobe cancellation, outperforming the considered benchmark designs while achieving a favorable trade-off between radar and communication performance.

\emph{Notation}: Bold lowercase and uppercase letters denote vectors and matrices, respectively. The superscripts $(\cdot)^T$, $(\cdot)^H$, and $(\cdot)^*$ denote transpose, Hermitian transpose, and conjugation; $\Re\{\cdot\}$ and $\Im\{\cdot\}$ denote real and imaginary parts. The norms $\|\cdot\|_2$, $\|\cdot\|_F$, and $\|\cdot\|_\infty$ denote the Euclidean (spectral), Frobenius, and matrix infinity norms, respectively. The operators $\operatorname{vec}(\cdot)$, $\operatorname{tr}(\cdot)$, $\otimes$, and $\odot$ denote vectorization, trace, Kronecker product, and Hadamard product, respectively; $[a]^+=\max\{a,0\}$ denotes the positive part.
\section{System Model}\label{sec:system}
\begin{figure}[!t]
	\centering
	\includegraphics[width=\columnwidth]{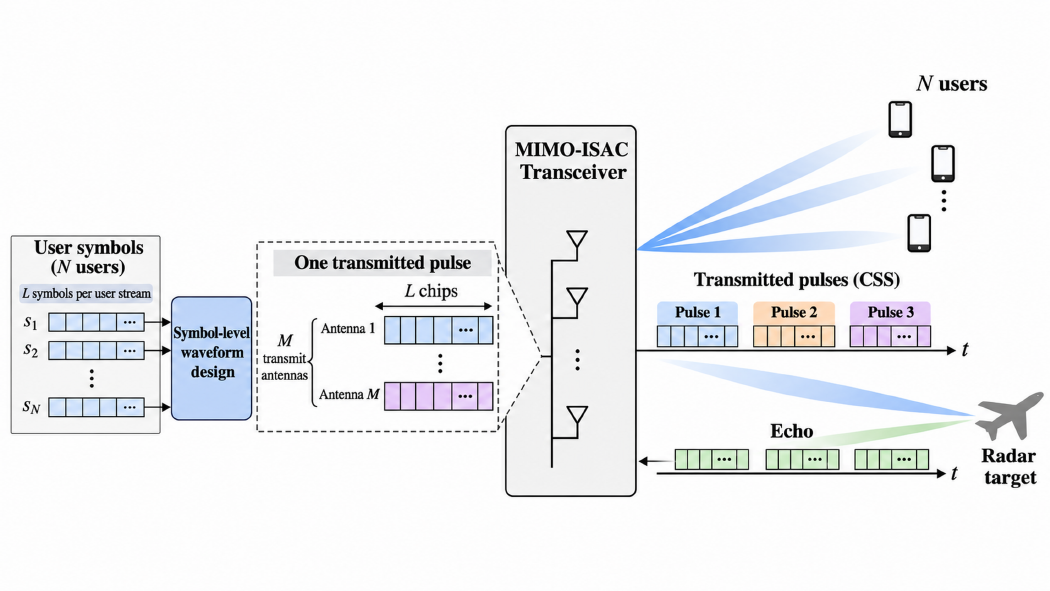}
	\caption{System model of the considered multiuser MIMO-ISAC system. Each pulse comprises $M$ transmit sequences of $L$ chips; three pulses are shown for illustration.}
	\label{fig:system}
\end{figure}

As illustrated in Fig.~\ref{fig:system}, we consider a multiuser MIMO-ISAC transmitter equipped with $M$ antennas, communicating with $N$ single-antenna users while illuminating a radar target. The radar transmitter and receiver are colocated, and the same transmitted signals are employed for both functions \cite{11283104}. We consider a group of $Q$ successive pulses, each comprising $L$ complex-valued chips, where $Q$ and $L$ are positive integers. The waveform of pulse $q\in\{1,\ldots,Q\}$ is denoted by $\mathbf X_q=[x_{m,\ell}^{(q)}]\in\mathbb C^{M\times L}$, where $x_{m,\ell}^{(q)}\in\mathbb C$ is the chip transmitted by antenna $m\in\{1,\ldots,M\}$ at time index $\ell\in\{1,\ldots,L\}$. We impose the constant-modulus condition $|x_{m,\ell}^{(q)}|=1$ for every antenna, chip, and pulse.

The information symbols assigned to pulse $q$ are arranged in $\mathbf S_q=[s_{u,\ell}^{(q)}]\in\mathcal A_P^{N\times L}$, where $u\in\{1,\ldots,N\}$ denotes the user index and $\mathcal A_P=\{\exp(\mathrm j2\pi b/P):b=0,\ldots,P-1\}$ is the unit-modulus $P$-PSK constellation. Thus, during each pulse, $N$ symbol streams of length $L$ are mapped to $M$ transmit sequences of length $L$. The symbol matrices may differ across pulses, while the $Q$ waveform matrices are designed jointly.

\subsection{Radar Correlation Criterion}\label{sec:radar}
To suppress range sidelobes and reduce mutual interference among the radar waveforms, we consider the aperiodic correlations of the transmit sequences \cite{Song2016,Rezaei2023}. For antennas $i,j\in\{1,\ldots,M\}$ and lag $k\in\{-(L-1),\ldots,L-1\}$, the correlation of pulse $q$ is defined as
\begin{equation}\label{eq:corr}
	r_{ij}^{(q)}(k)=\!\!\sum_{\substack{1\le\ell\le L\\1\le\ell+k\le L}}
	x_{i,\ell+k}^{(q)}\bigl(x_{j,\ell}^{(q)}\bigr)^*.
\end{equation}
For $i=j$, \eqref{eq:corr} yields the auto-correlation of the sequence transmitted by antenna $i$; for $i\ne j$, it yields the cross-correlation between the sequences transmitted by antennas $i$ and $j$. We combine the aperiodic correlations of each antenna pair across the $Q$ pulses \cite{Song2016,Rezaei2023}, i.e.,
\begin{equation}\label{eq:csscorr}
	\overline r_{ij}(k)=\frac{1}{Q}\sum_{q=1}^{Q}r_{ij}^{(q)}(k).
\end{equation}
Since the correlations are complex-valued, their summation across pulses can facilitate sidelobe cancellation. This mechanism is considered for all antenna pairs, including both auto- and cross-correlation terms, rather than being limited to the auto-correlation of a single sequence.

Let $\mathcal K=\{(i,j,k):1\le i,j\le M,\ |k|\le L-1,\ (i\ne j)\ \text{or}\ (k\ne0)\}$ denote the eligible correlation indices. The proposed MIMO complementary set peak sidelobe level (CSS--PSL) is
\begin{equation}\label{eq:csspsl}
	J_{\mathrm{CSS\text{-}PSL}}=\max_{(i,j,k)\in\mathcal K}
	\bigl|\overline r_{ij}(k)\bigr|.
\end{equation}
Thus, a large residual sidelobe at any lag or antenna pair is penalized, while cancellation among the $Q$ pulses is permitted.

\subsection{Multiuser Communications and Constructive Interference}\label{sec:communication}
Let $\mathbf H=[\mathbf h_1,\ldots,\mathbf h_N]\in\mathbb C^{M\times N}$ denote the downlink channel matrix, where $\mathbf h_u\in\mathbb C^M$ represents the channel vector from the transmitter to user $u$. We assume that the channel is known at the transmitter and remains constant over the $Q$ pulses \cite{10094604}. The transmitted chip vector at pulse $q$ and chip index $\ell$ is defined as $\mathbf x_{q,\ell}=[x_{1,\ell}^{(q)},\ldots,x_{M,\ell}^{(q)}]^{\mathsf T}\in\mathbb C^M$. Accordingly, the signal received by user $u$ is
\begin{equation}\label{eq:comm_rx}
	\widetilde y_{u,\ell}^{(q)}= y_{u,\ell}^{(q)}+n_{u,\ell}^{(q)},
\end{equation}
where $y_{u,\ell}^{(q)} = \mathbf h_u^{\mathsf H}\mathbf x_{q,\ell}$ is the noiseless received signal and $n_{u,\ell}^{(q)}\sim\mathcal{CN}(0,\sigma_u^2)$ is additive complex Gaussian noise. Since the user symbols and channels are known when the waveform is designed, symbol-level precoding can exploit constructive interference (CI) instead of necessarily suppressing all multiuser interference \cite{MasourosZheng2015,RangLiu2021,Feng2025}.

\begin{figure}[!t]
	\centering
	\includegraphics[width=\columnwidth]{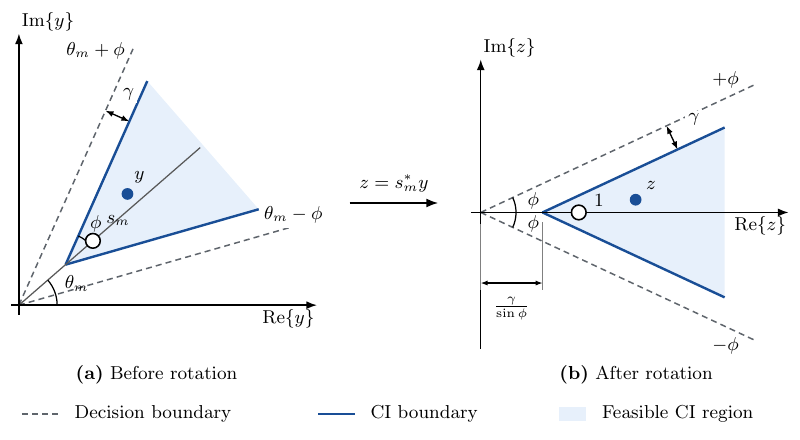}
	\caption{Illustration of the constructive-interference regions before and after symbol rotation for $P$-PSK signaling. Dashed lines denote decision boundaries and solid lines denote the CI boundaries.}
	\label{fig:ci}
\end{figure}

For $P$-PSK modulation, define $\phi=\pi/P$ as the half-angle between adjacent constellation points and let $z_{u,\ell}^{(q)}=(s_{u,\ell}^{(q)})^*y_{u,\ell}^{(q)}$ denote the rotated noiseless received signal. This rotation, obtained by multiplying the received signal by the conjugate of the desired symbol, aligns the corresponding decision region with the positive real axis, as illustrated in Fig.~\ref{fig:ci}. The signed distances to the two decision boundaries are then given by \cite{RangLiu2021,Haqiqatnejad2018}
\begin{equation}\label{eq:margin}
	g_{u,\ell}^{(q),\pm}=\sin\phi\,\Re\{z_{u,\ell}^{(q)}\}
	\pm\cos\phi\,\Im\{z_{u,\ell}^{(q)}\}.
\end{equation}
The coefficients in \eqref{eq:margin} define unit normals to the two decision boundaries, directed toward the intended decision region. Both distances must therefore be nonnegative for a noiseless signal in that region. More generally, the CI requirement is $g_{u,\ell}^{(q),\pm}\ge\gamma_u$, where $\gamma_u\ge0$ is the prescribed minimum distance from either decision boundary for user $u$. Equivalently, the CI constraints can be expressed as
$\sin\phi\,\Re\{z_{u,\ell}^{(q)}\}-\cos\phi\,|\Im\{z_{u,\ell}^{(q)}\}|\ge\gamma_u$.
As illustrated in Fig.~\ref{fig:ci}, a positive margin $\gamma_u$ shifts both decision boundaries inward, parallel to their original positions. The shifted boundaries intersect the positive real axis at $\gamma_u/\sin\phi$. Thus, the CI margin ensures that the received signal satisfies a minimum distance requirement with respect to both decision boundaries, rather than merely constraining its phase \cite{RangLiu2021,Haqiqatnejad2018}.

To balance the radar and communication requirements under the constant-modulus constraint, the margin violations are penalized as
\begin{equation}\label{eq:pci}
	P_{\rm CI}=\sum_{q=1}^{Q}\sum_{u=1}^{N}\sum_{\ell=1}^{L}
	\sum_{\sigma\in\{+,-\}}
	\bigl[\gamma_u-g_{u,\ell}^{(q),\sigma}\bigr]_+^2.
\end{equation}
This penalty vanishes when all margin requirements are met and grows quadratically with each violation. Because it is a soft penalty, finite weighting does not imply that every CI inequality is satisfied.

\section{Joint Waveform Design}\label{sec:problem}
This section formulates the joint radar--communication
waveform design and develops an MM algorithm to solve
the resulting nonconvex problem.
\subsection{Problem Formulation}\label{sec:formulation}
We approximate the expression in \eqref{eq:csspsl} using the standard $\ell_p$-norm surrogate for PSL minimization \cite{Song2016PSL,Rezaei2023}, yielding
\begin{equation}\label{eq:jp}
	J_p=\biggl(\sum_{(i,j,k)\in\mathcal K}
	\bigl|\overline r_{ij}(k)\bigr|^p\biggr)^{1/p},\qquad p\ge2.
\end{equation}
For finite $p\ge2$, $J_{\rm CSS\text{-}PSL}\le J_p\le |\mathcal K|^{1/p}J_{\rm CSS\text{-}PSL}$, where $|\mathcal K|$ is the cardinality of the index set; hence $J_p$ approaches the desired PSL as $p$ increases. Let $\rho\in[0,1]$ control the radar--communication trade-off and $\beta>0$ weight the communication penalty. Accordingly, the constant-modulus waveform design problem is formulated as
\begin{equation}\label{eq:joint}
	\begin{aligned}
		\underset{\{\mathbf X_q\}_{q=1}^{Q}}{\operatorname{minimize}}\quad
		&F_p=\rho J_p+(1-\rho)\frac{\beta}{Q}P_{\rm CI}\\
		\text{subject to}\quad&|x_{m,\ell}^{(q)}|=1,\quad\forall m,\ell,q.
	\end{aligned}
\end{equation}
The factor $1/Q$ makes the communication cost an average over pulses, consistent with the pulse averaging in \eqref{eq:csscorr}. The radar term jointly couples the waveform matrices across pulses, whereas each pulse's CI penalty depends on its corresponding symbol matrix. Consequently, the resulting objective, together with the unit-modulus constraints, makes \eqref{eq:joint} nonconvex.

\subsection{MM-Based Joint Waveform Design}\label{sec:solution}
The nonconvex problem \eqref{eq:joint} is addressed by majorization--minimization (MM). At iteration $t$, we first construct a surrogate for the CSS--PSL term that accounts for all $Q$ pulses, and then add a quadratic upper bound for the CI penalty of each pulse. Their sum reduces to a linear objective on the constant-modulus set, allowing an elementwise phase update.

\subsubsection{Radar surrogate}
Let $D=ML$ and $\mathbf v_q=\operatorname{vec}(\mathbf X_q^{\mathsf T})\in\mathbb C^D$. For $a=(i,j,k)\in\mathcal K$, define the correlation operator
\begin{equation}\label{eq:shiftop}
	\mathbf A_a=(\mathbf e_j\mathbf e_i^{\mathsf T})\otimes\mathbf U_k
	\in\mathbb C^{D\times D},
\end{equation}
where $\mathbf e_i\in\mathbb R^M$ is the $i$th canonical basis vector and $\mathbf U_k\in\mathbb R^{L\times L}$ is the $k$-lag shift matrix. Equation~\eqref{eq:csscorr} can then be expressed as
\begin{equation}\label{eq:csscombined}
	c_a=\frac1Q\sum_{q=1}^{Q}\mathbf v_q^{\mathsf H}\mathbf A_a\mathbf v_q.
\end{equation}
Thus, the radar weights are determined by the combined correlations $c_a$, while their variations depend on every pulse.

At the current waveforms, write $c_a^{(t)}=c_a(\{\mathbf v_q^{(t)}\})$, $\tau=J_p^{(t)}>0$, and $u_a=|c_a^{(t)}|/\tau$. Using the scalar $\ell_p$ majorization in \cite[Lemma~10]{Song2016PSL} and the concavity of the $p$th root gives, with $\Delta c_a=c_a-c_a^{(t)}$,
\begin{equation}\label{eq:radarbound}
	\begin{aligned}
		J_p\le\tau+\frac{\tau}{p}\sum_{a\in\mathcal K}\bigl[
		2\widehat w_a\Re\{(c_a^{(t)})^*\Delta c_a\}
		+\alpha_a|\Delta c_a|^2\bigr],
	\end{aligned}
\end{equation}
where the coefficients, evaluated at the current iterate, are
\begin{equation}\label{eq:pslweights}
	\begin{aligned}
		\widehat w_a&=\frac{p}{2\tau^2}u_a^{p-2},\\
		\alpha_a&=\frac{1+(p-1)u_a^p-pu_a^{p-1}}
		{\tau^2(1-u_a)^2}.
	\end{aligned}
\end{equation}
At $u_a=1$, the latter is interpreted by continuity as $p(p-1)/(2\tau^2)$; for $p=2$, both coefficients equal $1/\tau^2$.

To decouple the pulses, set $\Delta\mathbf Z_q=\mathbf v_q\mathbf v_q^{\mathsf H}-\mathbf v_q^{(t)}(\mathbf v_q^{(t)})^{\mathsf H}$. Since $\Delta c_a=Q^{-1}\sum_q\operatorname{tr}(\mathbf A_a\Delta\mathbf Z_q)$, Jensen's inequality followed by the orthogonality of the shift operators yields
\begin{equation}\label{eq:cssjensen}
	\sum_a\alpha_a|\Delta c_a|^2
	\le\frac{\lambda_1}{Q}\sum_q\|\Delta\mathbf Z_q\|_F^2,
	\quad\lambda_1=\max_a\alpha_a(L-|k_a|).
\end{equation}
Define the common Hermitian block-Toeplitz operator and its spectral upper bound as
\begin{equation}\label{eq:phimatrix}
	\mathbf R=\sum_{a\in\mathcal K}\widehat w_a(c_a^{(t)})^*\mathbf A_a,
	\qquad \lambda_2=\|\mathbf R\|_\infty.
\end{equation}
Because $\|\mathbf v_q\|_2^2=D$, we have $\|\Delta\mathbf Z_q\|_F^2=2D^2-2| (\mathbf v_q^{(t)})^{\mathsf H}\mathbf v_q|^2$. A further quadratic majorization \cite{Song2016,Sun2017MM,10356111}, using $\lambda_2$ as a spectral bound for $\mathbf R$, yields an affine radar surrogate with coefficient
\begin{equation}\label{eq:radarmm}
	\mathbf b_{r,q}^{(t)}=\frac{4\tau}{pQ}
	\bigl[\mathbf R-(\lambda_1D+\lambda_2)\mathbf I_D\bigr]
	\mathbf v_q^{(t)}.
\end{equation}
Crucially, $\mathbf R$, $\lambda_1$, and $\lambda_2$ are shared across pulses; only $\mathbf v_q^{(t)}$ differs in \eqref{eq:radarmm}. The scalar bound in \eqref{eq:radarbound} holds when $|c_a|\le\tau$ for all $a$; for $p>2$ the resulting radar surrogate is therefore local, and no global-optimality claim is made.

\subsubsection{Communication surrogate}
For each pulse, the squared-hinge penalty \eqref{eq:pci} is handled through its active margin violations. Let $\mathbf V_q^{\pm,(t)}\in\mathbb R_+^{N\times L}$ contain
\begin{equation}\label{eq:civiol}
	[\mathbf V_q^{\pm,(t)}]_{u,\ell}
	=\bigl[\gamma_u-g_{u,\ell}^{(q),\pm}(\mathbf X_q^{(t)})\bigr]_+.
\end{equation}
Writing $c_\pm=\sin\phi\pm\mathrm j\cos\phi$ and using the channel matrix $\mathbf H$ from \eqref{eq:comm_rx}, define
\begin{equation}\label{eq:cidescent}
	\mathbf D_q^{(t)}=\mathbf H\bigl[
	c_-(\mathbf V_q^{-,(t)}\odot\mathbf S_q)
	+c_+(\mathbf V_q^{+,(t)}\odot\mathbf S_q)
	\bigr].
\end{equation}
With the real Frobenius inner product, differentiation gives $\nabla P_{{\rm CI},q}(\mathbf X_q^{(t)})=-2\mathbf D_q^{(t)}$: satisfied margins have zero contribution, whereas violated margins are weighted by their shortfall and the corresponding user channels and symbols.

Let $\mathbf G_{q,\ell}\in\mathbb R^{2N\times2M}$ be the real linear map from the stacked real and imaginary parts of $\mathbf x_{q,\ell}$ to its $2N$ signed margins in \eqref{eq:margin}. Because the squared-hinge gradient is Lipschitz continuous, one may choose
\begin{equation}\label{eq:lc}
	L_{c,q}=2\max_{1\le\ell\le L}\|\mathbf G_{q,\ell}\|_2^2.
\end{equation}
The descent lemma \cite{Sun2017MM} then provides the global quadratic upper bound
\begin{equation}\label{eq:cisurrogate}
	\begin{aligned}
		P_{{\rm CI},q}(\mathbf X_q)\le{}&P_{{\rm CI},q}(\mathbf X_q^{(t)})
		-2\Re\operatorname{tr}\bigl[(\mathbf X_q-\mathbf X_q^{(t)})^{\mathsf H}\mathbf D_q^{(t)}\bigr]\\
		&+\frac{L_{c,q}}2\|\mathbf X_q-\mathbf X_q^{(t)}\|_F^2.
	\end{aligned}
\end{equation}
This bound is tight at the current waveform and introduces the CI penalty into the same quadratic-MM framework as the radar term, without replacing the soft penalty by hard symbol constraints.

\subsubsection{Joint update}
With $\mathbf d_q^{(t)}=\operatorname{vec}((\mathbf D_q^{(t)})^{\mathsf T})\in\mathbb C^D$, combine the two surrogates using the weights in \eqref{eq:joint}. After dropping constants on the unit-modulus set, the joint surrogate becomes
\begin{equation}\label{eq:totalsurrogate}
	\min_{|[\mathbf v_q]_d|=1}\ \sum_{q=1}^Q
	\Re\{\mathbf v_q^{\mathsf H}\mathbf b_q^{(t)}\},
\end{equation}
where
\begin{equation}\label{eq:totalmm}
	\mathbf b_q^{(t)}=\rho\mathbf b_{r,q}^{(t)}
	-\frac{(1-\rho)\beta}{Q}
	\bigl(2\mathbf d_q^{(t)}+L_{c,q}\mathbf v_q^{(t)}\bigr).
\end{equation}
The objective is separable over entries, so its constant-modulus minimizer has the closed form
\begin{equation}\label{eq:update}
	\mathbf v_q^{(t+1)}=\exp\bigl(\mathrm j\arg(-\mathbf b_q^{(t)})\bigr),
	\quad q=1,\ldots,Q,
\end{equation}
with elementwise operations; any entry with zero coefficient retains its current phase. Equation~\eqref{eq:update} jointly updates the pulses through the common radar correlations while enforcing the communication trade-off through their individual symbol-dependent penalties.

Algorithm~\ref{alg:mm} summarizes the procedure. Successive stages with increasing $p$ progressively emphasize the peak correlation; the preceding stage supplies the initialization for the next.
\begin{algorithm}[H]
	\caption{MM-based MIMO CSS--PSL waveform design}\label{alg:mm}
	\begin{algorithmic}[1]
		\REQUIRE $\mathbf H,\{\mathbf S_q\},\{\gamma_u\},\rho,\beta$; feasible $\{\mathbf X_q^{(0)}\}$; increasing $p$ schedule $\mathcal P$; tolerance $\epsilon$; maximum iterations $T_{\max}$.
		\STATE Compute $L_{c,q}$ using \eqref{eq:lc} for all pulses.
		\FOR{$p\in\mathcal P$}
		\STATE Set $t=0$.
		\REPEAT
		\STATE Evaluate $c_a^{(t)}$, $J_p^{(t)}$, and the weights \eqref{eq:pslweights}.
		\STATE Form $\mathbf R,\lambda_1,\lambda_2$ and $\mathbf b_{r,q}^{(t)}$ using \eqref{eq:cssjensen}--\eqref{eq:radarmm}.
		\FOR{$q=1,\ldots,Q$}
		\STATE Compute CI violations \eqref{eq:civiol}, $\mathbf D_q^{(t)}$ and $\mathbf b_q^{(t)}$ via \eqref{eq:cidescent}, \eqref{eq:totalmm}.
		\ENDFOR
		\STATE Update all $\{\mathbf v_q\}$ using \eqref{eq:update}; set $t\leftarrow t+1$.
		\UNTIL{relative change in $F_p$ is below $\epsilon$ or $t=T_{\max}$}
		\ENDFOR
		\ENSURE Designed waveforms $\{\mathbf X_q\}_{q=1}^Q$.
	\end{algorithmic}
\end{algorithm}
\section{Numerical Results}\label{sec:results}
The numerical study considers $M=4$ transmit antennas serving $N=2$ single-antenna users, with $L=256$ chips per pulse and $Q=3$ pulses per complementary set. The users employ Gray-coded quadrature phase shift keying (QPSK). Unless otherwise stated, the operating point is $(\rho,\gamma_1,\gamma_2,\beta)=(0.4,0.6,0.6,0.5)$, giving the CSS communication-penalty coefficient $\beta/Q=1/6$. 
We consider four independent channel realizations
$\mathbf{H}_i$, $i=1,\ldots,4$, with 16 symbol blocks
per channel and five random initializations per block.
The ISAC solution with the lowest final objective is
retained, while the radar-only reference uses the best
of ten initializations. The continuation schedule is
$p\in\{2,4,8,16,32,64,128\}$. The communication-only reference employs zero-forcing (ZF) precoding and is normalized to the same total transmit power as the proposed design but is not subject to a constant-modulus constraint.

\begin{figure}[!t]
	\centering
	\includegraphics[width=1\columnwidth]{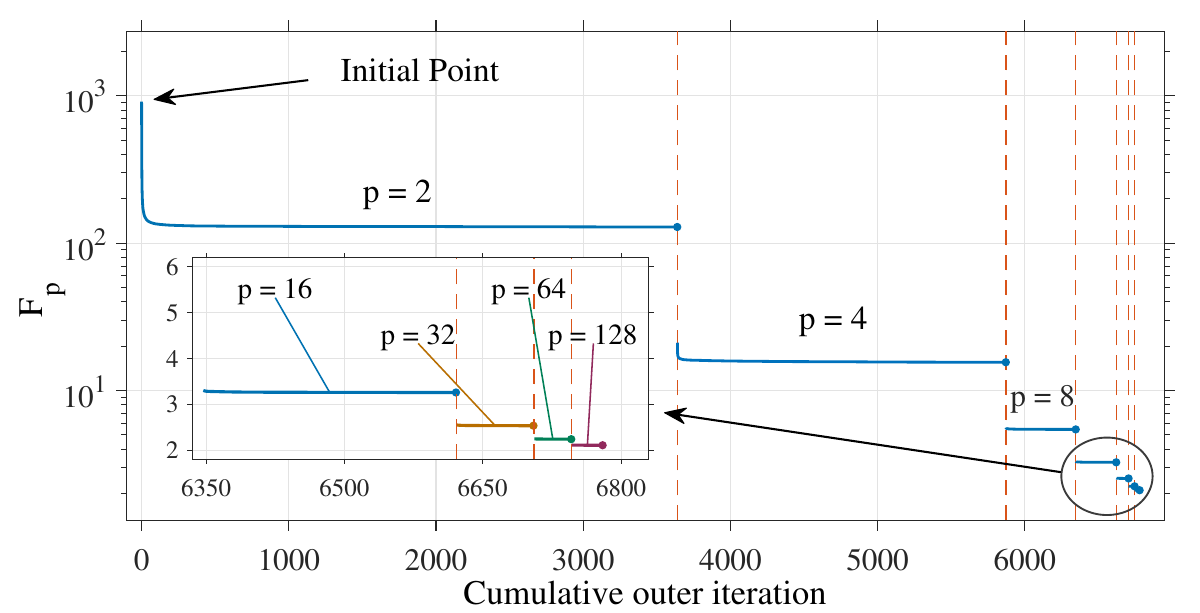}
	\caption{Objective Values of \eqref{eq:joint} versus cumulative outer iterations. }
	\label{fig:objective}
\end{figure}

Fig.~\ref{fig:objective} shows the sequence of objective function $F_p$ in \eqref{eq:joint}. Within each fixed-$p$ stage, the objective is non-increasing. As $p$ increases, the $\ell_p$-norm provides a progressively tighter approximation of the PSL, resulting in an overall decreasing trend. The changes at stage transitions arise from updating $p$, which alters the objective function, and do not indicate discontinuities in the waveform sequence.

\begin{figure}[!t]
	\centering
	\includegraphics[width=1\columnwidth, height=5.3cm]{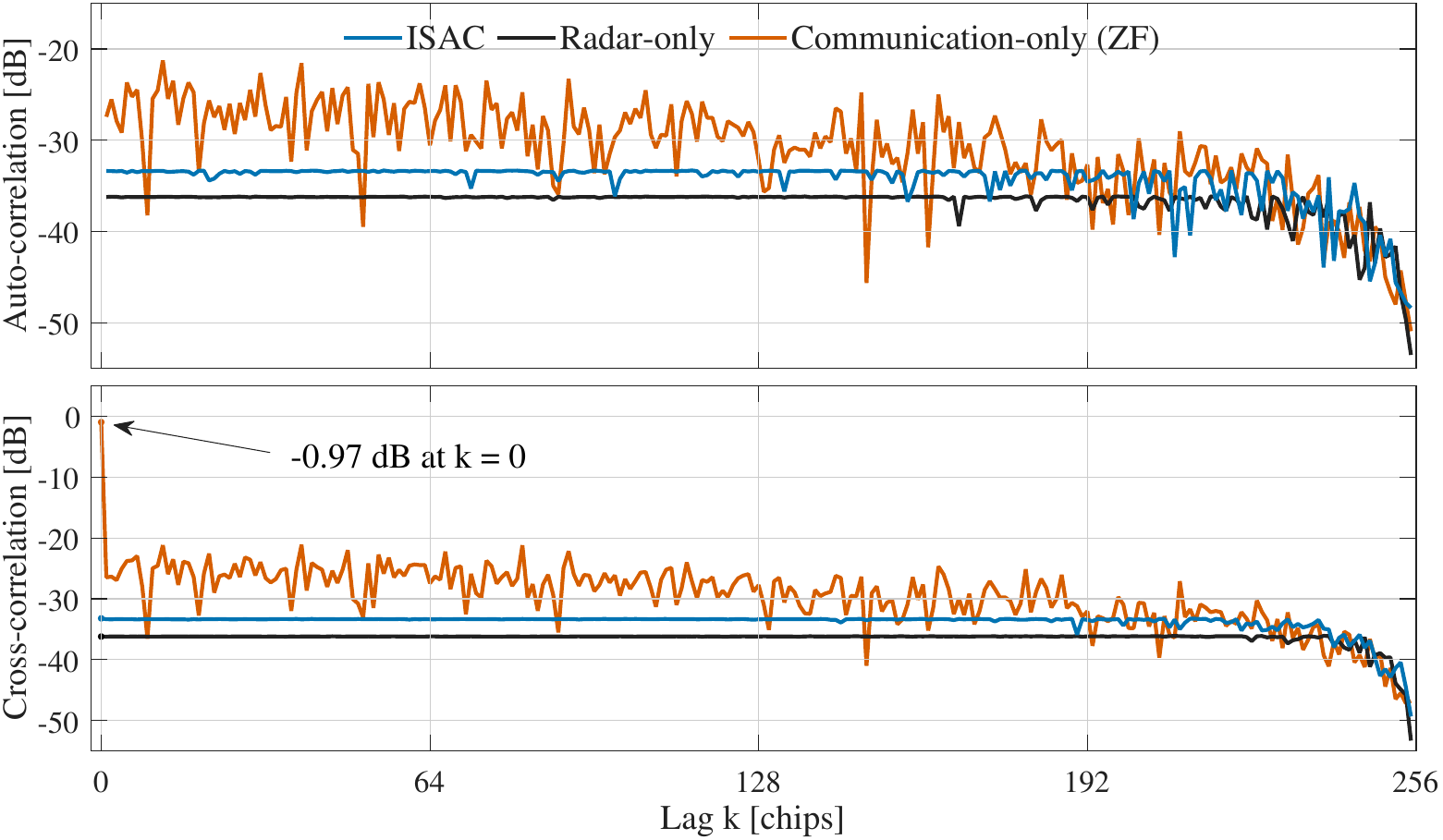}
	\caption{Auto- and cross-correlation responses of the
		coherently combined pulses for the ISAC, radar-only,
		and communication-only ZF designs.}
	\label{fig:corr}
\end{figure}

Fig.~\ref{fig:corr} compares the normalized correlation responses obtained by coherently combining the three pulses. At each lag, the auto-correlation curve is the maximum over the four transmit antennas, whereas the cross-correlation curve is the maximum over all distinct ordered antenna pairs. The zero-lag auto-correlation peaks are excluded, but the zero-lag cross-correlations are retained. The proposed ISAC waveform set achieves an overall PSL of $-33.21$ dB, compared with $-36.08$ dB for the radar-only case and $-0.97$ dB for the communication-only ZF reference, whose peak occurs at zero-lag cross-correlation. Regarding the peak-to-average power ratio (PAPR), the ISAC and radar-only designs employ constant-modulus waveforms and therefore have a chip-rate PAPR of $0$ dB. In contrast, the ZF design is constrained only in terms of total transmit power and exhibits a maximum chip-rate PAPR of $5.26$ dB across all transmit antennas and pulses.

\begin{figure}[!t]
	\centering
	\includegraphics[width=1\columnwidth, height=5.2cm]{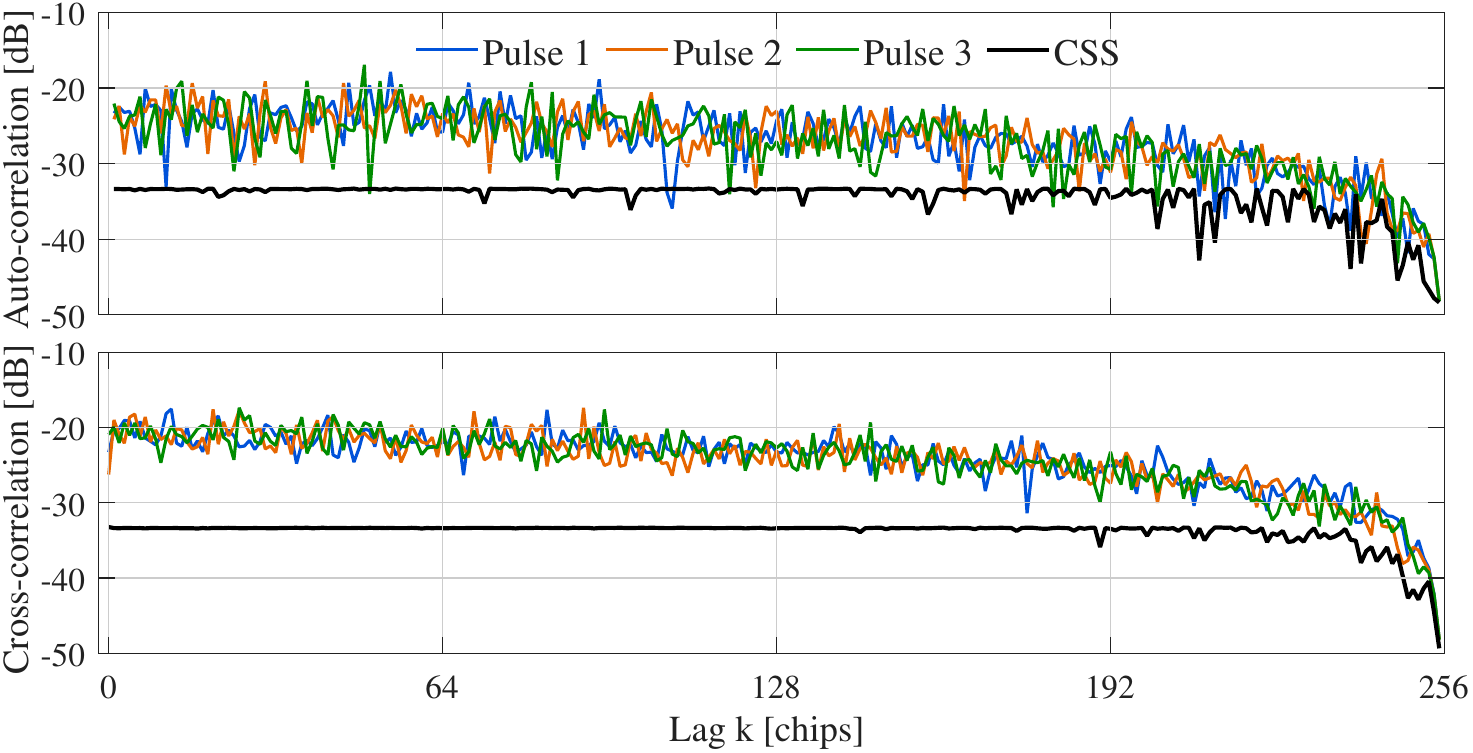}
	\caption{Auto- and cross-correlation sidelobes of the
		individual pulses and their coherent CSS combination
		for the selected ISAC design.}
	\label{fig:cssgain}
\end{figure}

Fig.~\ref{fig:cssgain} illustrates the effect of complementary combining using the same per-lag maxima for the individual pulses and their combination, with complex correlations summed before taking magnitudes. The individual pulses exhibit PSL values of $-17.53$, $-17.384$, and $-16.94$ dB, whereas their coherent combination attains $-33.21$ dB. This improvement demonstrates the role of cancellation among the complex correlations across pulses in suppressing the peak sidelobe, without requiring each pulse to exhibit a low PSL individually.

\begin{figure}[!t]
	\centering
	\includegraphics[width=.9\columnwidth]{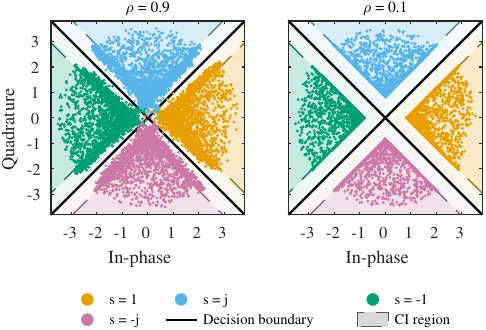}
	\caption{Noiseless received QPSK constellations for $\rho=0.9$ and $\rho=0.1$.}
	\label{fig:constellation}
\end{figure}

Fig.~\ref{fig:constellation} shows the noiseless received constellations for $\rho=0.9$ and $\rho=0.1$. As $\rho$ decreases, the median signed CI margin increases from $0.514$ to $0.597$, while the fraction of samples falling outside the correct decision region decreases from $0.21\%$ to zero. However, the fraction of samples below the prescribed CI margin is $76.8\%$ for $\rho=0.9$ and $78.9\%$ for $\rho=0.1$. Thus, although nearly all samples lie in the correct decision region, most do not satisfy the target margin. This behavior is consistent with the soft squared-hinge penalty, which penalizes margin violations without enforcing the CI constraints as hard constraints.

\begin{figure}[!t]
	\centering
	\includegraphics[width=1\columnwidth]{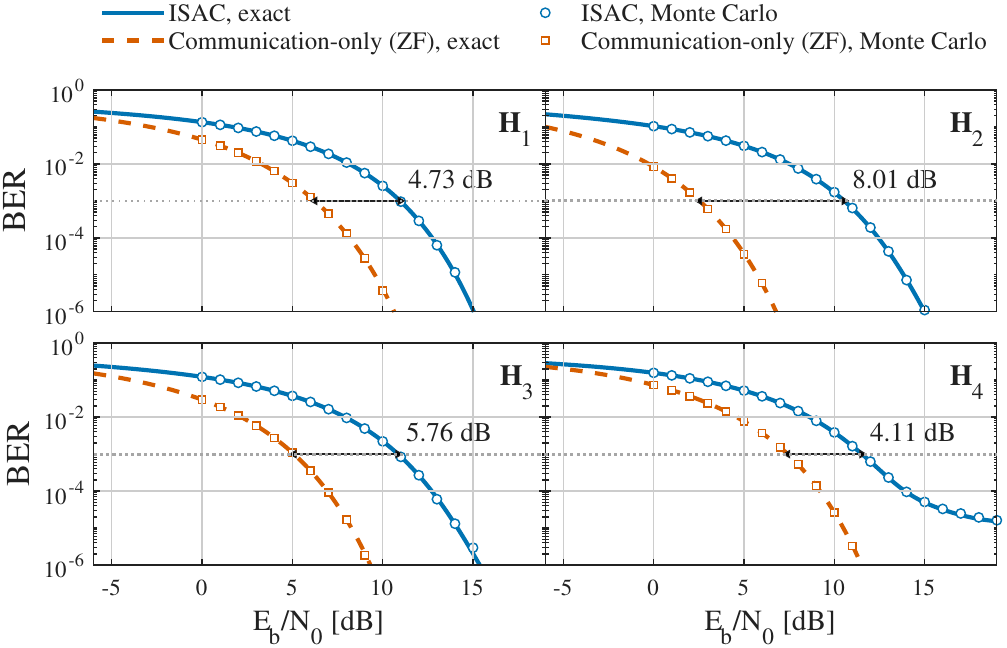}
	\caption{Average BER versus $E_b/N_0$ for the ISAC and
		equal-power ZF designs over four channel realizations. }
	\label{fig:ber}
\end{figure}

Following \cite{Zhou2019}, the exact conditional bit error
rate (BER) for Gray-coded QPSK is evaluated using the two signed decision-boundary distances in \eqref{eq:margin}. Let
$\eta=(E_b/N_0)_{\mathrm{dB}}$ denote the bit-energy-to-noise
ratio in decibels. For the equal-transmit-power comparison,
we set $P_T=M$ and use the common receiver-noise variance
$N_0(\eta)=P_T/[N b_s 10^{\eta/10}]$, where
$b_s=\log_2 P=2$ is the number of information bits per
QPSK symbol. For each channel realization, the analytical
BER is averaged over all users, pulses, chips, and
$B=16$ symbol blocks. Fig.~\ref{fig:ber} compares the analytical and Monte Carlo estimates of the average BER over the two users. At a target BER of $10^{-3}$, the ISAC waveforms require $4.73$, $8.01$, $5.76$, and $4.11$ dB higher $E_b/N_0$ than ZF for $\mathbf{H}_1$--$\mathbf{H}_4$, respectively. The maximum discrepancy in the required $E_b/N_0$ between the analytical and Monte Carlo results is
$0.035$ dB, validating the analytical evaluation. These results quantify the communication cost of the proposed sidelobe-suppression and constant-modulus requirements.
\section{Conclusion}\label{sec:conclusion}
This paper developed a unimodular complementary-set
waveform design for multiuser MIMO-ISAC, jointly
suppressing coherently combined PSL and penalizing CI
violations. An MM algorithm with closed-form phase updates
solves the resulting nonconvex problem. Simulations
demonstrate effective complementary sidelobe cancellation
and a favorable radar--communication tradeoff, with radar
performance approaching the radar-only benchmark while
maintaining reliable multiuser communication. Future work
includes channel-adaptive CI, multi-target range--angle
evaluation, and hard CI constraints.
\bibliographystyle{IEEEtran}
\bibliography{myreff}

\end{document}